\documentclass[preprint,12pt]{elsarticle}
\usepackage{fix-cm}
\journal{European Journal of Combinatorics}

\biboptions{sort&compress}

\usepackage{amsmath, amssymb, amsthm, mathtools}
\usepackage{enumitem}

\newtheorem{theorem}{Theorem}
\newtheorem{proposition}{Proposition}
\newtheorem{lemma}{Lemma}
\newtheorem{corollary}{Corollary}

\newcommand{\Rone}{\mathbb{R}_{\ge 0}}
\newcommand{\dprof}{\mathcal G}

\begin{document}

\begin{frontmatter}

\title{An Ordinal Theory of Robinson Spaces: From Single-Peaked Preferences to Forbidden Patterns}

\author[udec]{Christopher Thraves Caro}
\ead{cthraves@udec.cl}
\author[ecm]{Albert Tomasi\corref{cor1}
}
\ead{albert.tomasi@centrale-med.fr}

\cortext[cor1]{Corresponding author}
\address[udec]{Department of Mathematical Engineering, Universidad de Concepción, Chile}
\address[ecm]{École Centrale M\'editerranée, Marseille, France}

\begin{abstract}
We develop an ordinal theory of strict Robinson spaces based on preference profiles.
For complete strict profiles in which every agent ranks itself first, our
compatible orders are exactly the single-peaked axes. The additional issue
specific to Robinson realizability is whether all individual comparisons can
be represented simultaneously by one symmetric dissimilarity. We encode this
condition in a preference-profile digraph: its acyclicity is equivalent to
the existence of a strict symmetric realization, and, for an acyclic profile,
compatible orders are precisely the Robinson-compatible orders of every such
realization. The narcissistic structure reduces recognition to testing an
axis determined by any last-ranked agent. Together with the constraint
digraph, this gives an \(O(n^2)\)-time algorithm, matching the known
\(O(mn)\) bound for general single-peaked consistency when \(m=n\). For
partial profiles, we show that compatibility with a fixed order is equivalent
to acyclicity of the corresponding constraint digraph, whereas deciding
whether some compatible order exists is NP-complete
(Theorem~\ref{thm:partial-compatible-npc}). Thus, an analogous hardness
remains when agents and alternatives coincide, self-firstness is imposed,
and the completion must admit a global symmetric realization. Our principal
structural contribution is an exact forbidden-pattern characterization for a
fixed order: the closed constraint digraph of a locally coherent partial
profile is cyclic if and only if its pivot comparisons contain a canonical
pattern \(P_{2k}\), for some \(k\geq2\). Every \(P_{2k}\) is
deletion-minimal, and hence the canonical family is irredundant. We also
connect the framework with stable roommates and globally ranked pairs.
\end{abstract}


\end{frontmatter}

\section{Introduction}
\label{sec:intro}
Imagine a group of people, each of whom ranks all the others according to their suitability as roommates. One way to represent these rankings is to assign a dissimilarity score to every pair of people, with lower scores indicating greater compatibility. Since each score concerns the pair itself, it is symmetric. Each person's ranking is then obtained by ordering the scores assigned to the pairs containing that person. This raises a basic question: can every collection of individual rankings be represented by a single system of symmetric pairwise scores? As shown by Rodrigues-Neto~\cite{rodrigues2007representing}, the answer is negative. Nevertheless, he characterized precisely when such a representation exists.

Starting from a family of rankings that admits such a representation, we study the problem of characterizing when the people can be arranged in a linear order that is compatible with all their preferences. Imagine placing everyone in a row according to this order. Compatibility requires that, from the perspective of any person, the people encountered as one moves away from them in either direction never become more preferred. 

More formally, let $S$ be a finite set of $n$ elements, called \emph{agents}. Each agent $x\in S$ has a strict preference order $\prec_x$ on $S$, where $y\prec_x z$ means that $x$ prefers $y$ to $z$. We assume that every agent prefers itself to all other agents. This normalization makes $x$ the minimum element of $\prec_x$ and corresponds to assigning the diagonal pair $\{x,x\}$ dissimilarity value $0$, as required in a dissimilarity space, which describes the pairwise dissimilarities among a collection of objects. Thus, $\prec_x$ is a strict total order on $S$ whose minimum element is $x$. A \emph{preference profile} on $S$ is a collection $\{\prec_x\}_{x \in S}$ consisting of one preference order for each agent. 

We ask when there exists a total order $<$ on $S$ such that, for every three distinct agents $x,y,z\in S$, whenever $y$ lies between $x$ and $z$ in the order, agent $x$ prefers $y$ to $z$. That is, if
\[
x<y<z \ \text{ or }\ z<y<x
\ \text{ then }\ 
y\prec_x z.
\]
Such an order $<$ is said to be \emph{compatible} with the preference profile.

This compatibility condition is captured by the so-called \emph{Robinson matrices}: square symmetric nonnegative matrices whose entries are nondecreasing as one moves away from the main diagonal along any row or column. They arise naturally in the study of dissimilarity spaces. In this context, Robinson matrices formalize the intuitive notion that the objects admit a one-dimensional arrangement. They are central to seriation and to the reconstruction of linear orders from proximity data~\cite{robinson1951method,kendall1969incidence,liiv2010seriation,henderson2013using}.

Throughout this paper, Robinson realizability is understood in the strict
sense: for every \(x<y<z\), the realizing dissimilarity satisfies
\[
\rho(x,z)>\max\{\rho(x,y),\rho(y,z)\},
\]
and distinct unordered pairs of distinct agents receive distinct
dissimilarity values. This strictness matches the strict preference profiles
studied here; it is stronger than the non-strict Robinson condition commonly
used for matrices with ties.

The order sought here is familiar from social choice. For complete strict
profiles, an axis is compatible with all voters precisely when the profile is
single-peaked with respect to that axis. Escoffier, Lang, and
{\"O}zt{\"u}rk~\cite{escoffier2008single} recognize such profiles and construct an
axis in \(O(mn)\) time for \(m\) voters and \(n\) alternatives. Incomplete
preferences have also been studied in this setting. Fitzsimmons and
Lackner~\cite{fitzsimmons2020incomplete} define a profile to be possibly
single-peaked when each partial vote has a single-peaked completion with
respect to a common axis; they prove that finding such an axis is NP-complete
for profiles of partial orders, although testing a fixed axis is polynomial.

Our contribution begins where these single-peakedness results stop. In our
model, agents and alternatives are the same set and every agent ranks itself
first. More importantly, the completed preferences must be representable
simultaneously by one symmetric dissimilarity. Single-peakedness is a
condition on the votes separately and does not impose this global
representability condition. We encode it by a preference-profile digraph,
whose acyclicity is equivalent to the existence of a strict symmetric
realization. Adding the Robinson inequalities associated with a candidate
order gives a constraint digraph whose acyclicity captures the two conditions
at once. This yields an ordinal characterization of strict Robinson
realizability.

Our principal structural contribution is a forbidden-pattern characterization
for a fixed order. Given a locally coherent partial profile, we take the
closure of its constraint digraph and retain the pivot comparisons, namely
those made by an agent lying between the two alternatives. We prove in
Theorem~\ref{thm:canonical-obstruction-closure} that the closed digraph is
cyclic if and only if these pivot comparisons contain a copy of one of the
canonical patterns \(P_{2k}\). Thus, after all implied comparisons are made
explicit, every obstruction contains a literal member of a single family
indexed by the even integers. Moreover, every \(P_{2k}\) is
deletion-minimal: removing any one of its comparisons destroys all directed
cycles. Consequently, the family \(\{P_{2k}:k\geq2\}\) is irredundant.

The structural characterization is complemented by recognition and
complexity results. For complete profiles, the known \(O(mn)\) single-peaked
recognition bound specializes to \(O(n^2)\) in our setting. We recover this
bound through the constraint digraph and show a stronger structural fact: the
agent ranked last by any agent is an endpoint of every compatible order, and
its own preference order determines the compatible order up to reversal. For
partial profiles, the NP-completeness result of Fitzsimmons and Lackner does
not directly imply ours, because their voters need not be alternatives, need
not rank themselves first, and their completions need not admit a common
symmetric realization. By adapting their Betweenness mechanism, we show that
NP-completeness persists under all these additional restrictions. Finally, we
connect the framework with single-peaked preferences and the stable roommates
problem.

The remainder of the paper is organized as follows.
Section~\ref{sec:related} places our results in the literature on Robinson
spaces, symmetric representations, and complete and incomplete
single-peaked preferences. Section~\ref{sec:profiles} introduces the
preference-profile digraph, separates single-peaked compatibility from global
symmetric representability, establishes the equivalence with strict Robinson
realizations, and gives the specialized \(O(n^2)\)-time recognition
algorithm. Section~\ref{sec:partial-profiles} compares our completion notion
with possible single-peakedness and proves that deciding whether a
narcissistically admissible partial profile admits a globally realizable
compatible completion is NP-complete.
Section~\ref{sec:forbidden} develops the principal structural result: for a
fixed candidate order, it gives the canonical forbidden-pattern
characterization for locally coherent partial profiles and proves that the
canonical family is deletion-minimal and irredundant.
Section~\ref{sec:related-applications} applies the preceding results to the
stable roommates problem and to globally ranked-pairs matching objectives.
Finally, Section~\ref{sec:discussion} discusses algorithmic consequences
and possible extensions beyond linear Robinson spaces.

\section{Related work}
\label{sec:related}

Robinson matrices originate in seriation, the problem of arranging objects along a one-dimensional continuum so that nearby objects are more similar than distant ones. Robinson's archaeological ordering method~\cite{robinson1951method} and Kendall's connection between incidence matrices, interval graphs, and archaeological seriation~\cite{kendall1969incidence} are foundational contributions. Since then, seriation and matrix reordering have been used in a wide range of areas; Liiv~\cite{liiv2010seriation} gives a historical overview of the methods and their applications. In dissimilarity form, the Robinson condition provides the exact matrix monotonicity associated with such a linear arrangement.

Recognizing Robinsonian dissimilarities is a classical algorithmic problem. Chepoi and Fichet~\cite{chepoi1997recognition} gave an early polynomial-time recognition algorithm, and Pr\'ea and Fortin~\cite{prea2014optimal} later obtained an optimal algorithm. Laurent and Seminaroti developed recognition methods based on Lex-BFS and Similarity-First Search~\cite{laurent2017lex,laurent2017similarity}, while Fortin~\cite{fortin2017robinsonian} surveyed the remaining recognition challenges. More recent work exploits the internal decomposition of Robinson spaces: Carmona et al.~\cite{carmona2024modules,carmona2024two} study their module structure and derive simple optimal recognition algorithms. Related variants include incomplete Robinsonian matrices~\cite{aracena2021recognition} and approximation in the presence of errors, which is computationally hard in the $\ell_\infty$ setting~\cite{chepoi2009seriation}.

Several generalizations replace the underlying linear arrangement by a different geometry. Circular seriation asks for a cyclic rather than a linear order and leads to circular Robinson matrices~\cite{armstrong2021optimal,carmona2023simple}. Tree-Robinson dissimilarities replace the compatible path by a compatible tree~\cite{prea2026tree}. These models retain numerical dissimilarities as their primitive data.

The preference-profile viewpoint comes from a different line of work.
Rodrigues-Neto~\cite{rodrigues2007representing} characterized the strict
preference profiles representable by symmetric utilities, and Abraham et
al.~\cite{Abraham01012008} studied stable roommates instances in which all
pairs of agents have a global ranking. These results concern consistency
between different agents' comparisons, the feature captured here by the
preference-profile digraph.

The order-compatibility component is single-peaked consistency. Escoffier,
Lang, and {\"O}zt{\"u}rk~\cite{escoffier2008single} gave an \(O(mn)\)-time
algorithm that recognizes whether \(m\) complete votes over \(n\)
alternatives admit a common single-peaked axis. Their Lemma~1~\cite[Lemma 1]{escoffier2008single} also observes
that every alternative ranked last by some voter must be an endpoint of any
compatible axis. In our model there are \(n\) voters and \(n\) alternatives,
so their algorithm already gives an \(O(n^2)\) recognition bound. Our
Lemma~\ref{lem:last-ranked-candidate} exploits the additional identification
of voters with alternatives and self-firstness: the last-ranked alternative
is itself a voter whose preference order determines the entire axis, up to
reversal. Thus, our recognition argument is more rigid and is expressed by a
single acyclicity test, but it does not improve the asymptotic bound known for
general complete profiles.

Fitzsimmons and Lackner~\cite{fitzsimmons2020incomplete} study profiles of
partial orders. Their notion of possible single-peakedness asks whether each
partial vote can be completed to a total vote so that all completed votes are
single-peaked with respect to a common axis. They show that a fixed axis can
be verified in polynomial time and that finding an axis is NP-complete,
already for local weak orders, by a reduction from Betweenness. Our partial
model differs in three ways: each alternative is also an agent with its own
vote, self-first comparisons are imposed, and the completed profile must be
acyclic, equivalently representable by one symmetric dissimilarity. Therefore
their hardness result does not directly imply Theorem~\ref{thm:partial-compatible-npc}.
Our proof adapts the same Betweenness principle and shows that hardness
survives these additional requirements. For a fixed axis, their obstruction
conditions ensure that the votes can be completed independently; our
Lemma~\ref{lem:partial-compatible-acyclic} adds the global cross-agent
consistency condition through the constraint digraph.

Bartholdi and Trick~\cite{bartholdi1986stable} studied complete, strict,
narcissistic, and single-peaked preference profiles, and Bredereck et
al.~\cite{bredereck2020stable} extended their analysis to profiles with ties
and to single-crossing preferences. For complete strict profiles in which
every agent ranks itself first, our compatible orders coincide with
single-peaked axes (Proposition~\ref{prop:compatible-single-peaked}).
Bredereck et al.~\cite[Proposition~3]{bredereck2020stable} further showed
that every single-crossing order of a complete narcissistic profile is also
single-peaked; hence every such order is compatible in our setting, while the
converse is false.

The distinction between the preceding work and ours is therefore the global
ordinal realization problem. Single-peakedness imposes monotonicity on each
vote separately, whereas a Robinson realization requires all comparisons to
arise simultaneously from one symmetric dissimilarity. By
Rodrigues-Neto's characterization, this additional condition is exactly
acyclicity of the preference-profile digraph. Combining the two conditions
yields Theorem~\ref{thm:compatible--robcompatible}. To the best of our
knowledge, this is the first formulation of Robinson realizability directly
in terms of preference profiles and their ordinal constraint digraphs.


\section{Preference profiles and Robinson realizations}
\label{sec:profiles}
Let $S$ be a finite set of agents and let $\{\prec_x\}_{x \in S}$ be a preference profile on $S$. 
We say that a total order $<$ on $S$ is \emph{compatible} with the profile if for every three distinct agents $x,y,z\in S$,
\[
x<y<z \ \text{ or }\ z<y<x
\ \text{ implies }\ 
y\prec_x z.
\]
Note that the reverse of a compatible order is also compatible. Our main question is to determine when a preference profile admits a compatible order. 

Following the standard definition used, for example, by Escoffier et
al.~\cite{escoffier2008single} and Bredereck et
al.~\cite{bredereck2020stable}, a preference profile
\(\mathcal P=\{\prec_x\}_{x\in S}\) to be \emph{single-peaked with
respect to} a total order \(<\) on \(S\) if, for every agent \(x\in S\)
and every three distinct agents \(a,b,c\in S\),
\[
a<b<c
\quad\text{and}\quad
a\prec_x b
\quad\Longrightarrow\quad
b\prec_x c.
\]
A profile is \emph{single-peaked} if it is single-peaked with respect
to some total order on \(S\).

\begin{proposition}
\label{prop:compatible-single-peaked}
Let \(\mathcal P\) be a complete strict preference profile in which every agent ranks itself first. A total order \(<\) is compatible with \(\mathcal P\) if and only if \(\mathcal P\) is single-peaked with respect to \(<\).
\end{proposition}

\begin{proof}
Every agent \(x\) has peak \(x\). Hence, on either side of \(x\), the
single-peakedness condition says exactly that alternatives become less
preferred as one moves away from \(x\). This is precisely the compatibility
condition.
\end{proof}

Consequently, the existence of a compatible order for a complete profile is
a special case of single-peaked consistency. Escoffier et
al.~\cite[Proposition~2]{escoffier2008single} solve the latter problem in
\(O(mn)\) time for \(m\) voters and \(n\) alternatives, which becomes
\(O(n^2)\) here. The rest of this section addresses the additional Robinson
question: whether the comparisons of all agents admit one symmetric
dissimilarity representation. It also gives a particularly simple
recognition procedure tailored to the narcissistic setting.

Let \(S\) be a finite set of agents, and let \(\mathcal P=\{\prec_x\}_{x\in S}\) be a preference profile on \(S\). We associate with \(\mathcal P\) a directed graph whose vertex set is
\[
V=\bigl\{\{x,y\}\colon x,y\in S\bigr\},
\]
where pairs with repeated elements are allowed. In particular, \(\{x,x\}\) represents the diagonal pair associated with agent \(x\).

For each \(x\in S\), write its preference order as
\[
x=y_1\prec_x y_2\prec_x\cdots\prec_x y_n.
\]
We represent this order by the directed path
\[
Q_x:\quad
\{x,y_1\}\longrightarrow
\{x,y_2\}\longrightarrow\cdots\longrightarrow
\{x,y_n\}.
\]
The arcs of \(Q_x\) encode only the adjacent comparisons
\(y_i\prec_x y_{i+1}\). No additional arc is introduced for a
nonadjacent comparison: for \(i<j\), the comparison
\(y_i\prec_x y_j\) is represented by the directed path from
\(\{x,y_i\}\) to \(\{x,y_j\}\) in \(Q_x\). The
\emph{preference-profile digraph}, denoted by \(\dprof(\mathcal P)\), is
obtained by taking the union of these paths over all agents:
\[
\dprof(\mathcal P)=\bigcup_{x\in S}Q_x.
\]
Since the pairs are unordered, the vertex \(\{x,y\}\) belongs to both the
path associated with \(x\) and the path associated with \(y\).
Consequently, although each \(Q_x\) is a directed path, their union may
contain directed cycles.

We say that a preference profile \(\mathcal P\) is \emph{acyclic} if its
preference-profile digraph \(\dprof(\mathcal P)\) is acyclic. The following
lemma gives the equivalent characterization in terms of cyclic sequences of
agents.

\begin{lemma}
\label{lem:acyclic-agent-sequence}
The digraph \(\dprof(\mathcal P)\) contains a directed cycle if and only if
there exist an integer \(k\geq 3\) and \emph{pairwise distinct} agents
\[
x(1),x(2),\ldots,x(k)\in S
\]
such that
\[
x(t-1)\prec_{x(t)}x(t+1)
\qquad\text{for every }t\in\{1,\ldots,k\},
\]
where the indices are taken modulo \(k\), so that
\(x(0)=x(k)\) and \(x(k+1)=x(1)\).
\end{lemma}

\begin{proof}
Suppose first that such a sequence exists. For every
\(t\in\{1,\ldots,k\}\), the comparison
\(x(t-1)\prec_{x(t)}x(t+1)\) yields a directed path in \(Q_{x(t)}\) from
\[
\{x(t-1),x(t)\}
\quad\text{to}\quad
\{x(t),x(t+1)\}.
\]
Concatenating these paths produces a closed directed walk in
\(\dprof(\mathcal P)\), which contains a directed cycle.

Conversely, let \(C\) be a directed cycle in \(\dprof(\mathcal P)\).
Decompose \(C\) into maximal directed subpaths contained in the paths
\(Q_x\). Let \(x(1),\ldots,x(m)\) be their respective agents, listed in
cyclic order. Two distinct paths \(Q_x\) and \(Q_y\) intersect only at the
pair-vertex \(\{x,y\}\). Hence the subpath contained in \(Q_{x(t)}\) starts
at \(\{x(t-1),x(t)\}\) and ends at
\(\{x(t),x(t+1)\}\). It follows that
\[
x(t-1)\prec_{x(t)}x(t+1)
\qquad\text{for every }t\in\{1,\ldots,m\}.
\]
Moreover, \(m\geq 3\), since a single directed path \(Q_x\) is acyclic and
two distinct such paths intersect in at most one vertex.

It remains to show that the agents can be taken pairwise distinct. Among
all cyclic sequences of length at least three satisfying the displayed
comparisons, choose one of minimum length. Suppose that it contains two
occurrences of the same agent \(x\), say \(x(i)=x(j)=x\). Set
\[
a=x(i-1),\qquad b=x(i+1),\qquad
c=x(j-1),\qquad d=x(j+1).
\]
The two comparisons at these occurrences of \(x\) give
\[
a\prec_x b
\qquad\text{and}\qquad
c\prec_x d.
\]
At least one of \(c\prec_x b\) and \(a\prec_x d\) holds. Indeed, if
\(c\not\prec_x b\), then either \(b=c\), in which case
\(a\prec_x b=c\prec_x d\), or \(b\prec_x c\); in both cases transitivity
gives \(a\prec_x d\).

If \(c\prec_x b\), the portion of the sequence from the occurrence
\(x(i)\) to the occurrence \(x(j)\), with the latter occurrence removed,
forms a shorter cyclic sequence satisfying the same type of comparisons.
If \(a\prec_x d\), the complementary portion gives such a shorter cyclic
sequence. In either case the new sequence has length at least three,
because its closing comparison is strict. This contradicts minimality.
Therefore the agents in a minimum-length sequence are pairwise distinct.
\end{proof}

We call a sequence satisfying Lemma~\ref{lem:acyclic-agent-sequence} a
\emph{preference cycle}; its length is \(k\). Thus, a profile is acyclic
if and only if it contains no preference cycle.

A \emph{dissimilarity} on $S$ is a function $\rho\colon S\times S\to\Rone$ satisfying
\(
\rho(x,y)=\rho(y,x)\geq 0
\)
for all $x,y\in S$, and such that $\rho(x,y)=0$ if and only if $x=y$. The value $\rho(x,y)$ is called the \emph{dissimilarity} between $x$ and $y$. A dissimilarity is \emph{strict} if 
\(
\rho(x,y)\neq\rho(u,v)
\)
whenever $\{x,y\}$ and $\{u,v\}$ are distinct pairs of distinct agents.
We say that a dissimilarity $\rho$ on $S$ \emph{realizes} a preference profile $\{\prec_x\}_{x\in S}$ if, for all $x,y,z\in S$,
\[
\rho(x,y)<\rho(x,z)
\quad\Longleftrightarrow\quad
y\prec_x z.
\]

By Lemma~\ref{lem:acyclic-agent-sequence}, this graph-theoretic definition
of acyclicity is equivalent to the cyclic agent-sequence formulation used
by Rodrigues-Neto~\cite{rodrigues2007representing}. Rodrigues-Neto proved
that a preference profile
\(\mathcal P=\{\prec_x\}_{x\in S}\) admits a realizing dissimilarity if and
only if it is acyclic. Suppose that \(\mathcal P\) is acyclic. Then
\(\dprof(\mathcal P)\) is a directed acyclic graph and therefore admits a
topological ordering
\[
\pi\colon V\bigl(\dprof(\mathcal P)\bigr)\longrightarrow
\{1,\ldots,|V(\dprof(\mathcal P))|\}.
\]
We may then define
\[
\rho(x,y)=
\begin{cases}
0, & \text{if }x=y,\\
\pi(\{x,y\}), & \text{if }x\neq y.
\end{cases}
\]
Since the vertices of \(\dprof(\mathcal P)\) are unordered pairs, \(\rho\) is symmetric. Moreover, if \(y\prec_x z\), then \(\dprof(\mathcal P)\) contains a directed path from \(\{x,y\}\) to \(\{x,z\}\). Hence,
\(
\pi(\{x,y\})<\pi(\{x,z\}),
\)
and consequently \(\rho(x,y)<\rho(x,z)\). Conversely, if \(z\prec_x y\), then the same argument gives \(\rho(x,z)<\rho(x,y)\). Since \(\prec_x\) is a strict total order, it follows that
\[
\rho(x,y)<\rho(x,z)
\quad\Longleftrightarrow\quad
y\prec_x z.
\]
Thus, \(\rho\) realizes \(\mathcal P\). Since \(\pi\) assigns distinct values to distinct vertices, \(\rho\) is a strict dissimilarity.
 
A pair $(S,\rho)$, where $\rho$ is a dissimilarity on $S$, is called a \emph{dissimilarity space}. We say that a total order $<$ on $S$ is \emph{Robinson-compatible} with $\rho$ if for every triple $x < y < z$ in $S$,
\[
\rho(x, z) > \max\{\rho(x, y),\ \rho(y, z)\}.
\]  
A dissimilarity space is \emph{strict Robinson} if it admits a Robinson-compatible order.  
We call a strict dissimilarity \(\rho\) a \emph{strict Robinson realization} of a preference profile \(\mathcal P\) if \(\rho\) realizes \(\mathcal P\) and \((S,\rho)\) is a strict Robinson space. Throughout this paper, the term \emph{Robinson realization} has the same meaning.

Our first main result is the following.

\begin{theorem}\label{thm:compatible--robcompatible}
   Let \(S\) be a finite set of agents, and let
\(\mathcal P=\{\prec_x\}_{x\in S}\) be an acyclic preference profile on \(S\). Then \(\mathcal P\) admits a
compatible order if and only if there exists a strict dissimilarity
\(\rho\) realizing \(\mathcal P\) such that \((S,\rho)\) is a strict Robinson space.
    
    Moreover, for any dissimilarity \(\rho\) realizing \(\mathcal P\), a total order \(<\) on \(S\) is compatible with \(\mathcal P\) if and only if \(<\) is Robinson-compatible with \(\rho\).
\end{theorem}

\begin{proof}
Let \(\rho\) be any dissimilarity realizing \(\mathcal P\), and let
\(x<y<z\). Compatibility at the two endpoints of the triple is equivalent
to
\[
y\prec_x z
\qquad\text{and}\qquad
y\prec_z x.
\]
Because \(\rho\) realizes \(\mathcal P\), these comparisons are equivalent
to
\[
\rho(x,y)<\rho(x,z)
\qquad\text{and}\qquad
\rho(y,z)<\rho(x,z),
\]
which is exactly the strict Robinson inequality for \(x<y<z\). Therefore,
a total order is compatible with \(\mathcal P\) if and only if it is
Robinson-compatible with \(\rho\). Finally, acyclicity of \(\mathcal P\)
guarantees the existence of a strict realizing dissimilarity by the
characterization of Rodrigues-Neto~\cite{rodrigues2007representing}, proving
the first assertion as well.
\end{proof}

For algorithmic purposes, we combine the two sets of ordinal constraints in
one directed graph. Let \(S\) be a set of agents with preference profile
\(\mathcal P\), and let \(<\) be a total order on \(S\). We define
\(D(\mathcal P,<)\) as the directed graph obtained from
\(\dprof(\mathcal P)\) by adding the following arcs. For every three
distinct agents \(x,y,z\in S\), we add the arc
\[
\{x,y\}\longrightarrow\{x,z\}
\]
whenever
\[
x<y<z
\qquad\text{or}\qquad
z<y<x,
\]
and \(y\) and \(z\) are consecutive with respect to \(<\). We call these additional arcs \emph{Robinson arcs}. Each Robinson arc represents the inequality
\(\rho(x,y)<\rho(x,z)\).
Thus, \(D(\mathcal P,<)\) contains both the adjacent-comparison arcs of
\(\dprof(\mathcal P)\) and the Robinson arcs induced by the order \(<\).
It is enough to add Robinson arcs between consecutive elements, since all
the remaining Robinson inequalities follow by transitivity. Throughout,
an arbitrary preference comparison is represented by reachability in
\(\dprof(\mathcal P)\), not necessarily by a single arc.

\begin{lemma}
\label{lem:acyclicD}
Let \(S\) be a set of agents with an acyclic preference profile
\(\mathcal P\), and let \(<\) be a total order on \(S\). Then
\(D(\mathcal P,<)\) is acyclic if and only if \(<\) is compatible
with \(\mathcal P\).
\end{lemma}

\begin{proof}
Recall that \(D(\mathcal P,<)\) is obtained from \(\dprof(\mathcal P)\) by adding the Robinson arcs induced by \(<\).

Suppose first that \(<\) is compatible with \(\mathcal P\). Every Robinson arc
\[
\{x,y\}\longrightarrow\{x,z\}
\]
has \(y\) between \(x\) and \(z\) in the order \(<\). Compatibility gives \(y\prec_x z\), so \(\dprof(\mathcal P)\) contains a directed path from \(\{x,y\}\) to \(\{x,z\}\). Thus, every Robinson arc is oriented in the same direction as an existing directed path in \(\dprof(\mathcal P)\). Since \(\mathcal P\) is acyclic, \(\dprof(\mathcal P)\) is acyclic, and adding such arcs cannot create a directed cycle. Therefore, \(D(\mathcal P,<)\) is acyclic.

Conversely, suppose that \(D(\mathcal P,<)\) is acyclic, and let \(x,y,z\in S\) be distinct agents such that
\[
x<y<z
\qquad\text{or}\qquad
z<y<x.
\]
The Robinson arcs induce a directed path from \(\{x,y\}\) to \(\{x,z\}\). If \(y\not\prec_x z\), then \(z\prec_x y\), because \(\prec_x\) is a strict total order. Hence, \(\dprof(\mathcal P)\) contains a directed path from \(\{x,z\}\) to \(\{x,y\}\). These two paths form a directed cycle in \(D(\mathcal P,<)\), a contradiction. Therefore, \(y\prec_x z\), and \(<\) is compatible with \(\mathcal P\).
\end{proof}

We conclude this section by considering the following recognition problem:
given an acyclic preference profile \(\mathcal P\), decide whether
\(\mathcal P\) admits a compatible order and, if so, construct one. Although
the \(O(n^2)\) bound follows from the general algorithm of Escoffier et
al.~\cite{escoffier2008single}, the narcissistic structure makes the
algorithm especially simple: one preference order supplies the only
candidate axis, up to reversal, and one directed-acyclicity test verifies it.

\begin{lemma}
\label{lem:last-ranked-candidate}
Let \(\mathcal P=\{\prec_x\}_{x\in S}\) be a preference profile on \(S\),
and let \(y\in S\). If \(e_y\) denotes the agent ranked last by \(y\) among
all agents in \(S\) (including \(y\), whom \(y\) ranks first), then
\(\mathcal P\) admits a compatible order if and only if the order
\(\prec_{e_y}\) is compatible with \(\mathcal P\).
\end{lemma}

The agent \(y\) in Lemma~\ref{lem:last-ranked-candidate} is arbitrary.
Thus, every \(y\in S\) yields a valid candidate test: the profile admits a
compatible order if and only if \(\prec_{e_y}\) is compatible with it.

\begin{proof}
If \(\prec_{e_y}\) is compatible with \(\mathcal P\), then, by definition,
\(\mathcal P\) admits a compatible order.

Conversely, suppose that \(<\) is a compatible order for \(\mathcal P\).
By the endpoint observation of Escoffier et
al.~\cite[Lemma~1]{escoffier2008single}, an alternative ranked last by a
voter must be an endpoint of every compatible axis. Hence \(e_y\) is an
endpoint of \(<\).

Since the reverse of a compatible order is also compatible, we may orient
\(<\) so that \(e_y\) is its minimum element. Write
\[
e_y=x_1<x_2<\cdots<x_n.
\]
For every \(1\leq i<j\leq n\), the preference order of \(e_y\) satisfies
\(
x_i\prec_{e_y}x_j.
\)
Indeed, this follows from the fact that \(e_y\) ranks itself first when
\(i=1\), and from compatibility applied to
\(
e_y<x_i<x_j
\)
when \(i\geq2\). Consequently,
\[
e_y=x_1\prec_{e_y}x_2\prec_{e_y}\cdots\prec_{e_y}x_n.
\]
Thus, the total order \(\prec_{e_y}\) coincides with \(<\), and hence it is
compatible with \(\mathcal P\).
\end{proof}

In general single-peaked profiles, a last-ranked alternative determines only
an endpoint and a profile may admit many axes. Lemma~\ref{lem:last-ranked-candidate}
is stronger because \(e_y\) is also an agent and ranks itself first: if a
compatible order exists, it is \(\prec_{e_y}\) or its reverse. In particular,
the compatible order is unique up to reversal.

\begin{theorem}
\label{thm:recognition-compatible-order}
Given an acyclic preference profile \(\mathcal P\) on \(n\) agents, one can
decide whether \(\mathcal P\) admits a compatible order, and construct one
whenever it exists, in \(O(n^2)\) time.
\end{theorem}

\begin{proof}
Fix any agent \(y\in S\), let \(e_y\) be the agent ranked last by \(y\),
and take \(\prec_{e_y}\) as the candidate order. By
Lemmas~\ref{lem:last-ranked-candidate} and~\ref{lem:acyclicD}, the profile
admits a compatible order if and only if the single digraph
\(D(\mathcal P,\prec_{e_y})\) is acyclic. This digraph has \(O(n^2)\)
vertices and \(O(n^2)\) arcs: \(\dprof(\mathcal P)\) is the union of \(n\)
paths of length \(O(n)\), and there are \(O(n^2)\) elementary Robinson
arcs. A topological sort therefore performs the test in \(O(n^2)\) time.
If the digraph is acyclic, the algorithm returns \(\prec_{e_y}\); otherwise
no compatible order exists.
\end{proof}

Thus, the algorithm matches the general \(O(mn)\) bound of Escoffier et
al.~\cite{escoffier2008single} when \(m=n\), but its form is particularly
direct: construct one graph and test it for a directed cycle. Moreover, the
same graph is not merely an implementation device. Its two types of arcs
separate the two ingredients of a Robinson realization---the profile arcs
encode global symmetric representability, and the Robinson arcs encode
compatibility with the candidate order.

\section{Partial preference profiles}
\label{sec:partial-profiles}

We now consider preference profiles in which only some comparisons are
specified. This is related to the possible-single-peakedness model of
Fitzsimmons and Lackner~\cite{fitzsimmons2020incomplete}: in both models,
one asks whether the specified comparisons can be extended consistently
with a common axis. Their votes are arbitrary partial orders and may be
completed independently. Here, by contrast, agents and alternatives are the
same set, self-firstness is compulsory, and the completed profile must also
be acyclic, so that all comparisons admit one symmetric dissimilarity
representation.

A \emph{partial preference profile} on \(S\) is a collection
\[
\mathcal Q=\{\prec_x^{\mathcal Q}\}_{x\in S},
\]
where each \(\prec_x^{\mathcal Q}\) is a set of strict preference
comparisons between agents in \(S\). Thus, a comparison
\[
y\prec_x^{\mathcal Q}z
\]
means that agent \(x\) is required to prefer \(y\) to \(z\), while the
absence of either comparison between \(y\) and \(z\) means that their
relative order is unspecified. We do not require the specified comparisons
of an agent to be transitively closed; they are constraints to be satisfied
by a complete extension, and their transitive consequences are represented
by reachability in the digraph below. Thus, our input format also allows
sparser descriptions than an explicitly given partial order.

A partial preference profile \(\mathcal Q\) is \emph{narcissistically
admissible} if, for every \(x,z\in S\) with \(z\ne x\), it does not contain
the comparison
\[
z\prec_x^{\mathcal Q}x.
\]
The comparison \(x\prec_x^{\mathcal Q}z\) may be explicitly specified or
omitted; in either case, it is treated as an implicit constraint. Thus,
every narcissistically admissible partial profile requires each agent to
rank itself first in every complete extension. Throughout this section,
all partial preference profiles are assumed to be narcissistically
admissible.

We write \(|\mathcal Q|\) for the number of comparisons explicitly
specified in \(\mathcal Q\); the implicit comparisons
\(x\prec_x^{\mathcal Q}z\) are not counted in \(|\mathcal Q|\).

As with complete preference profiles, we represent a specified comparison
\(y\prec_x^{\mathcal Q}z\) by the arc
\[
\{x,y\}\longrightarrow\{x,z\}.
\]
Thus, in a partial profile every explicitly specified comparison is
represented by a single arc. This differs from \(\dprof(\mathcal P)\) for
a complete profile, where only adjacent comparisons are arcs and all other
comparisons are represented by directed paths.
In addition, for every \(x,z\in S\) with \(z\ne x\), we include the
implicit arc
\[
\{x,x\}\longrightarrow\{x,z\}.
\]
The partial profile \(\mathcal Q\) is \emph{acyclic} if the digraph formed
by all its specified and implicit comparisons is acyclic.

A complete preference profile
\(\widehat{\mathcal P}=\{\widehat{\prec}_x\}_{x\in S}\) \emph{extends}
\(\mathcal Q\) if
\[
y\prec_x^{\mathcal Q}z
\quad\Longrightarrow\quad
y\mathrel{\widehat{\prec}_x}z
\]
for every \(x,y,z\in S\). We say that a total order \(<\) on \(S\) is
\emph{compatible with \(\mathcal Q\)} if there exists an acyclic complete
preference profile \(\widehat{\mathcal P}\) extending \(\mathcal Q\) such
that \(<\) is compatible with \(\widehat{\mathcal P}\).

Equivalently, for every \(x<y<z\), the extension must satisfy
\begin{align}
\textnormal{(R1)}\qquad
&y\mathrel{\widehat{\prec}_x}z,
\label{eq:partial-R1}\\
\textnormal{(R2)}\qquad
&y\mathrel{\widehat{\prec}_z}x.
\label{eq:partial-R2}
\end{align}
Condition \textnormal{(R1)} imposes compatibility at the left endpoint
of the triple, while \textnormal{(R2)} imposes compatibility at its right
endpoint.

For a narcissistically admissible partial preference profile \(\mathcal Q\)
and a total order \(<\), let \(D(\mathcal Q,<)\) be the digraph obtained
from its specified and implicit arcs by adding all the elementary Robinson
arcs induced by \(<\).

\begin{lemma}
\label{lem:partial-compatible-acyclic}
A total order \(<\) is compatible with a narcissistically admissible partial
preference profile \(\mathcal Q\) if and only if
\(D(\mathcal Q,<)\) is acyclic.
\end{lemma}

\begin{proof}
Suppose first that \(<\) is compatible with \(\mathcal Q\). By definition,
there exists an acyclic complete preference profile
\(\widehat{\mathcal P}\) extending \(\mathcal Q\) such that \(<\) is
compatible with \(\widehat{\mathcal P}\). By
Lemma~\ref{lem:acyclicD}, the digraph
\(
D(\widehat{\mathcal P},<)
\)
is acyclic. Since \(\widehat{\mathcal P}\) extends \(\mathcal Q\), every
specified or implicit arc of \(\mathcal Q\) has the same orientation as a
directed path in \(D(\widehat{\mathcal P},<)\). The same is true of every
Robinson arc induced by \(<\). Hence \(D(\mathcal Q,<)\) is a subgraph of
the transitive closure of \(D(\widehat{\mathcal P},<)\), and is therefore
acyclic.

Conversely, suppose that \(D(\mathcal Q,<)\) is acyclic, and let
\(\triangleleft\) be a topological ordering of its pair-vertices. Define
a complete preference profile
\(\widehat{\mathcal P}=\{\widehat{\prec}_x\}_{x\in S}\) by setting
\[
y\mathrel{\widehat{\prec}_x}z
\quad\Longleftrightarrow\quad
\{x,y\}\mathrel{\triangleleft}\{x,z\}
\]
for all \(x,y,z\in S\) with \(y\ne z\). This defines a strict total order
for each agent \(x\). Moreover, the implicit arcs
\(\{x,x\}\to\{x,z\}\) ensure that \(x\mathrel{\widehat{\prec}_x}z\) for
every \(z\ne x\), so every agent ranks itself first.

The profile \(\widehat{\mathcal P}\) extends \(\mathcal Q\), since every
specified comparison of \(\mathcal Q\) is an arc of
\(D(\mathcal Q,<)\). Moreover, every adjacent-comparison arc of
\(\dprof(\widehat{\mathcal P})\), as well as every Robinson arc induced by
\(<\), is oriented forward in \(\triangleleft\). Hence
\(
D(\widehat{\mathcal P},<)
\)
is acyclic. In particular, \(\widehat{\mathcal P}\) is acyclic, and
Lemma~\ref{lem:acyclicD} implies that \(<\) is compatible with
\(\widehat{\mathcal P}\). Therefore, \(<\) is compatible with the partial
preference profile \(\mathcal Q\).
\end{proof}

Fitzsimmons and Lackner~\cite[Proposition~1]{fitzsimmons2020incomplete}
show that possible single-peakedness with respect to a fixed axis is
polynomial-time decidable for arbitrary profiles of partial orders.
Lemma~\ref{lem:partial-compatible-acyclic} gives the corresponding test in
our globally realizable model: it requires only a topological sort of a
digraph with \(O(n^2)\) vertices and \(O(n^2+|\mathcal Q|)\) arcs.

We study the following recognition problem.

\medskip
\noindent
\textsc{Partial-Profile Compatible Order}

\smallskip
\noindent
\emph{Input:} A narcissistically admissible partial preference profile
\(\mathcal Q\) on a finite set \(S\).

\noindent
\emph{Question:} Does \(\mathcal Q\) admit a compatible order?

\begin{theorem}
\label{thm:partial-compatible-npc}
\textsc{Partial-Profile Compatible Order} is NP-complete.
\end{theorem}

\begin{proof}
Membership in NP follows immediately from
Lemma~\ref{lem:partial-compatible-acyclic}. A certificate is a total order
\(<\), encoded by a list of the \(n\) agents. It has polynomial size, and
\(D(\mathcal Q,<)\), with \(O(n^2)\) vertices and
\(O(n^2+|\mathcal Q|)\) arcs, can be tested for acyclicity in polynomial
time.

For NP-hardness, we adapt the Betweenness construction used for incomplete
single-peaked profiles by Fitzsimmons and
Lackner~\cite[Theorem~1]{fitzsimmons2020incomplete}. Recall that
\textsc{Betweenness} is NP-complete~\cite{opatrny1979total}: given a set
\(U\) and ordered triples \(\mathcal T\), one asks for a total order in
which, for every \((x,y,z)\in\mathcal T\), the element \(y\) lies between
\(x\) and \(z\).

Set \(S=U\). For every \((x,y,z)\in\mathcal T\), specify
\begin{equation}
y\prec_x^{\mathcal Q}z
\qquad\text{and}\qquad
y\prec_z^{\mathcal Q}x.
\label{eq:betweenness-comparisons}
\end{equation}
These comparisons are narcissistically admissible because \(x,y,z\) are
distinct. The construction has size \(O(|U|+|\mathcal T|)\).

Suppose that \(<\) satisfies the Betweenness instance. For each triple,
\(y\) lies between \(x\) and \(z\), so the two comparisons
in~\eqref{eq:betweenness-comparisons} are precisely the compatibility
requirements at the two endpoints. Thus, every specified arc is implied by
the Robinson arcs for \(<\). Every Robinson arc strictly increases the span
of its pair-vertex in \(<\), so the Robinson arcs are acyclic. The implicit
self-first arcs have only diagonal pair-vertices as tails, and hence cannot
create a cycle. Consequently,
\(D(\mathcal Q,<)\) is acyclic, and
Lemma~\ref{lem:partial-compatible-acyclic} shows that \(<\) is compatible
with \(\mathcal Q\).

Conversely, let \(<\) be compatible with \(\mathcal Q\), and consider
\((x,y,z)\in\mathcal T\). If \(z\) lay between \(x\) and \(y\),
compatibility at \(x\) would give \(z\prec_x y\), contradicting
\(y\prec_x^{\mathcal Q}z\). If \(x\) lay between \(y\) and \(z\),
compatibility at \(z\) would give \(x\prec_z y\), contradicting
\(y\prec_z^{\mathcal Q}x\). Therefore \(y\) lies between \(x\) and \(z\),
and \(<\) satisfies every triple of \(\mathcal T\).
\end{proof}

Fitzsimmons and Lackner's theorem establishes hardness when voters and
alternatives are separate and only per-vote single-peaked completions are
required. The theorem above is not a direct corollary: the two comparisons
for each triple are assigned to the endpoint agents themselves, every agent
is constrained to rank itself first, and the completion must be globally
acyclic. Conversely, our input consists of arbitrary specified comparisons
rather than transitively closed partial orders. Thus, neither hardness result
subsumes the other. Our reduction shows that the Betweenness mechanism
survives the additional narcissistic and global-realizability requirements;
in a yes-instance, its constraints and the Robinson arcs lie in one acyclic
pair-vertex digraph.

\providecommand{\src}{\operatorname{src}}
\providecommand{\tgt}{\operatorname{tgt}}

\section{Canonical forbidden patterns for a fixed order}
\label{sec:forbidden}

In the preceding section, the order of the agents was part of the solution,
and we showed that deciding whether a partial preference profile admits a
compatible order is NP-complete. We now fix a total order and identify the
obstructions to acyclicity. The main consequence for complete profiles is
the following: if a complete profile is compatible with the fixed order,
then it is acyclic if and only if its pivot assignment contains no copy of
\(P_{2k}\), for any \(k\geq2\). Thus, within the class of compatible
profiles, the patterns \(P_{2k}\) are precisely the obstructions to a global
symmetric dissimilarity representation.

We prove a more general statement for locally coherent partial profiles.
After taking the closure of such a profile, we retain only the comparisons
made by an agent lying between the two alternatives and show that the closed
constraint digraph is cyclic if and only if the resulting set contains a
copy of \(P_{2k}\). We also prove that every \(P_{2k}\) is deletion-minimal:
removing any one of its comparisons destroys all directed cycles. Hence no
member of the canonical family is redundant.

Throughout this section, let \(<\) be a fixed total order on a finite set
\(S\). After relabeling, we write
\[
1<2<\cdots<n.
\]
For \(i<j\), the notation \([i,j]\) stands for the pair-vertex
\(\{i,j\}\), identified when convenient with the interval from \(i\) to
\(j\).

\subsection{Local coherence, closure, and pivot comparisons}

For \(i<t<j\), the comparisons
\[
i\prec_t j
\qquad\text{and}\qquad
j\prec_t i
\]
are called \emph{pivot comparisons}. Every other comparison is an
\emph{end comparison}. Compatibility with \(<\) fixes the end comparisons:
for every \(i<t<j\), it requires
\[
t\prec_i j
\qquad\text{and}\qquad
t\prec_j i.
\]

A partial preference profile \(\mathcal P\) is \emph{locally coherent with
respect to \(<\)} if it is contained in a complete preference profile
compatible with \(<\); this complete extension is not required to be
acyclic. In particular, every specified end comparison has the orientation
prescribed by \(<\), and the pivot comparisons satisfy the propagation
conditions
\begin{align}
i\prec_t j
&\ \Longrightarrow\ h\prec_t j
&&\text{for every }i<h<t,
\tag{K1}\label{eq:K1-closure}\\
j\prec_t i
&\ \Longrightarrow\ h\prec_t i
&&\text{for every }t<h<j.
\tag{K2}\label{eq:K2-closure}
\end{align}
Thus, local coherence is an extendability condition and does not require
\(\mathcal P\) to be complete.

Recall that \(D(\mathcal P,<)\) is obtained from the specified comparison
arcs of \(\mathcal P\) by adding the elementary Robinson arcs
\[
[i,j]\longrightarrow[i,j+1]
\qquad\text{and}\qquad
[i,j]\longrightarrow[i-1,j],
\]
whenever the displayed indices exist. Hence, using only Robinson arcs,
\[
[i,j]\leadsto[k,\ell]
\quad\Longleftrightarrow\quad
[i,j]\subsetneq[k,\ell].
\]

Since \(<\) remains fixed, we suppress it from the notation for the
closure. The \emph{closure} \(\operatorname{cl}(\mathcal P)\) consists of
all inequalities \(y\prec_x z\) for which \(D(\mathcal P,<)\) contains a
directed path from \(\{x,y\}\) to \(\{x,z\}\). If both orientations are
implied, both are retained. Thus, the closure is a system of implied
inequalities and need not itself be acyclic.

\begin{lemma}
\label{lem:closure-same-reachability}
The digraphs \(D(\mathcal P,<)\) and
\(D(\operatorname{cl}(\mathcal P),<)\) have the same reachability
relation. In particular, one is cyclic if and only if the other is cyclic.
\end{lemma}

\begin{proof}
Every comparison of \(\mathcal P\) belongs to
\(\operatorname{cl}(\mathcal P)\). Conversely, every comparison arc added
in the closure represents a directed path in \(D(\mathcal P,<)\), and the
Robinson arcs are the same in both digraphs. Thus, passing to the closure
only adds shortcut arcs and does not change reachability.
\end{proof}

Let \(F(\mathcal P,<)\) be the set of all pivot comparisons in
\(\operatorname{cl}(\mathcal P)\):
\begin{align*}
F(\mathcal P,<)
={}&\{i\prec_t j:
i<t<j\text{ and }i\prec_t j\in\operatorname{cl}(\mathcal P)\}\\
&\mathbin{\cup}
\{j\prec_t i:
i<t<j\text{ and }j\prec_t i\in\operatorname{cl}(\mathcal P)\}.
\end{align*}
We abbreviate this set to \(F\) when \(\mathcal P\) and \(<\) are clear.
Notice that \(F\) need not be acyclic, if the closed digraph has
a cycle, it may contain both orientations of the same pivot comparison.

A \emph{pattern} is a set of pivot comparisons contained in the pivot
comparisons of some complete profile compatible with \(<\). For a pattern
\(Q\), the digraph \(D(Q,<)\) consists of its comparison arcs together with
all Robinson arcs induced by \(<\).

\begin{lemma}[Extraction of a cyclic pivot pattern]
\label{lem:extract-pivot-pattern}
Let \(\mathcal P\) be a locally coherent partial preference profile. If
\(D(\operatorname{cl}(\mathcal P),<)\) is cyclic, then \(F\) contains a
pattern \(Q_0\) such that \(D(Q_0,<)\) is cyclic.
\end{lemma}

\begin{proof}
By Lemma~\ref{lem:closure-same-reachability}, the digraph
\(D(\mathcal P,<)\) contains a directed cycle. Every end comparison on this
cycle has the orientation prescribed by \(<\). Indeed, local coherence places
\(\mathcal P\) inside a complete profile compatible with \(<\), and
compatibility fixes the orientation of every end comparison. Each such arc
can therefore be replaced by a Robinson path with the same endpoints. After
all such replacements, we obtain a closed directed walk whose non-Robinson
arcs are pivot comparisons of \(\mathcal P\). The walk contains a directed
cycle. Let \(Q_0\) be the set of pivot comparisons used by this cycle. Then
\(Q_0\subseteq F\) and \(D(Q_0,<)\) is cyclic.

Finally, local coherence gives a complete profile compatible with \(<\)
that extends \(\mathcal P\). Its pivot comparisons contain \(Q_0\), so
\(Q_0\) is a pattern.
\end{proof}

\subsection{The canonical patterns}

\begin{figure}
    \centering
    \includegraphics[width=0.8\linewidth]{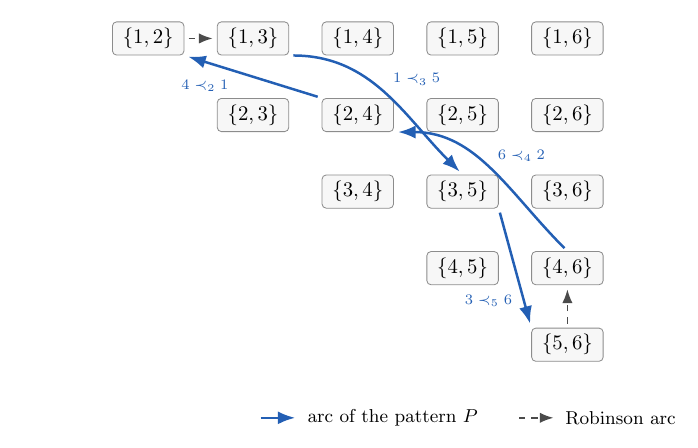}
    \caption{A depiction of $P_6$.}
    \label{fig:placeholder}
\end{figure}

Let
\[
A=\{a_1<a_2<\cdots<a_{2k}\}
\]
be an ordered set of \(2k\) agents, where \(k\geq2\). Define
\(P_{2k}(A)\) as the union of the following two chains:
\begin{align*}
\mathcal S_{\mathrm{odd}}(A)
&=
\bigcup_{r=1}^{k-2}
\{a_{2r-1}\prec_{a_{2r+1}}a_{2r+3}\}
\ \cup\
\{a_{2k-3}\prec_{a_{2k-1}}a_{2k}\},\\
\mathcal S_{\mathrm{even}}(A)
&=
\bigcup_{r=2}^{k-1}
\{a_{2r+2}\prec_{a_{2r}}a_{2r-2}\}
\ \cup\
\{a_4\prec_{a_2}a_1\}.
\end{align*}
Empty unions are omitted. In particular,
\[
P_4(A)=
\{a_1\prec_{a_3}a_4,\ a_4\prec_{a_2}a_1\}.
\]
When \(A=\{1,\ldots,2k\}\), we simply write \(P_{2k}\). A set of
pivot comparisons \emph{contains a copy of \(P_{2k}\)} if it contains
\(P_{2k}(A)\) for some ordered subset \(A\) of its ground set. Figure~\ref{fig:placeholder} shows $P_6$. 

\begin{theorem}[Canonical obstruction in the closure]
\label{thm:canonical-obstruction-closure}
Let \(\mathcal P\) be a locally coherent partial preference profile, and
let \(<\) be a total order on its ground set. Then
\[
D(\operatorname{cl}(\mathcal P),<)
\text{ contains a directed cycle}
\]
if and only if \(F(\mathcal P,<)\) contains a copy of \(P_{2k}\) for
some \(k\geq2\).
\end{theorem}

One implication is immediate. If \(F\) contains \(P_{2k}(A)\), its
comparisons and two Robinson paths form the directed cycle
\begin{equation}
\label{eq:canonical-cycle-closure}
\begin{aligned}
\relax[a_1,a_2]
&\leadsto[a_1,a_3]
\longrightarrow[a_3,a_5]
\longrightarrow\cdots
\longrightarrow[a_{2k-3},a_{2k-1}]
\longrightarrow[a_{2k-1},a_{2k}]\\
&\leadsto[a_{2k-2},a_{2k}]
\longrightarrow[a_{2k-4},a_{2k-2}]
\longrightarrow\cdots
\longrightarrow[a_2,a_4]
\longrightarrow[a_1,a_2].
\end{aligned}
\end{equation}
Since all its comparison arcs belong to \(\operatorname{cl}(\mathcal P)\),
this is a cycle of \(D(\operatorname{cl}(\mathcal P),<)\). The rest of the
section proves the converse.

\subsection{Minimal cyclic patterns}

For a pivot comparison \(c\), let \(\src(c)\) and \(\tgt(c)\) denote its
source and target pair-vertices. Thus, if \(i<t<j\), the comparison
\(i\prec_t j\) has source \([i,t]\) and target \([t,j]\), and is called
\emph{downward}; the reverse comparison has source \([t,j]\) and target
\([i,t]\), and is called \emph{upward}.

A \emph{circuit} of a pattern \(Q\) is a cyclic sequence
\((c_1,\ldots,c_r)\) of comparisons of \(Q\) such that
\[
\tgt(c_s)\subseteq\src(c_{s+1})
\qquad(1\leq s\leq r),
\]
where indices are taken cyclically. Since Robinson arcs strictly enlarge
intervals, \(D(Q,<)\) is cyclic if and only if \(Q\) has a circuit.

The canonical patterns are not only sufficient to create a cycle; each of
them is a minimal obstruction.

\begin{proposition}[Minimality of the canonical patterns]
\label{prop:canonical-pattern-minimality}
For every ordered set \(A=\{a_1<\cdots<a_{2k}\}\), where \(k\geq2\),
the digraph \(D(P_{2k}(A),<)\) is cyclic, whereas
\[
D(P_{2k}(A)\setminus\{c\},<)
\]
is acyclic for every comparison \(c\in P_{2k}(A)\). Consequently, no
proper subpattern of \(P_{2k}(A)\) induces a directed cycle.
\end{proposition}

\begin{proof}
The cycle in~\eqref{eq:canonical-cycle-closure} proves the first assertion.
Put \(m=2k\) and define
\[
W_1=[a_1,a_2],
\qquad
W_i=[a_{i-1},a_{i+1}]\quad(2\leq i\leq m-1),
\qquad
W_m=[a_{m-1},a_m].
\]
The comparison arcs of \(P_{2k}(A)\) are exactly
\[
W_{2s}\longrightarrow W_{2s+2}
\qquad\text{and}\qquad
W_{2s+1}\longrightarrow W_{2s-1}
\qquad(1\leq s\leq k-1).
\]
Among the intervals \(W_1,\ldots,W_m\), the only strict containments are
\[
W_1\subsetneq W_2
\qquad\text{and}\qquad
W_m\subsetneq W_{m-1}.
\]

Consider any circuit formed from comparisons of \(P_{2k}(A)\). After a
comparison whose target is an internal vertex \(W_i\), the next comparison
is forced to have source \(W_i\). At the two extremes, the only possible
continuations are the Robinson jumps from \(W_1\) to \(W_2\) and from
\(W_m\) to \(W_{m-1}\). Therefore, once a comparison is used, the circuit
is forced to traverse
\[
W_2,W_4,\ldots,W_m,
W_{m-1},W_{m-3},\ldots,W_1
\]
and then return to \(W_2\). In particular, every circuit uses every
comparison of \(P_{2k}(A)\). Deleting any comparison therefore eliminates
all circuits. Since cyclicity is equivalent to the existence of a circuit,
the resulting digraph is acyclic. The same holds for every proper
subpattern.
\end{proof}

The immediate weakenings of \(i\prec_t j\) are
\[
i+1\prec_t j\quad(i+1<t),
\qquad
i\prec_t j+1\quad(j<n),
\]
and those of \(j\prec_t i\) are
\[
j-1\prec_t i\quad(t<j-1),
\qquad
j\prec_t i-1\quad(i>1).
\]
Equivalently, an immediate weakening shrinks the source interval or enlarges
the target interval by one position.

\begin{lemma}[Minimal cyclic witness]
\label{lem:minimal-cyclic-witness}
Under the hypotheses of Theorem~\ref{thm:canonical-obstruction-closure}, if
the closed digraph is cyclic, then \(F\) contains a cyclic pattern \(Q\)
with the following properties:
\begin{enumerate}
\item \(D(Q\setminus\{c\},<)\) is acyclic for every \(c\in Q\);
\item if \(c'\) is an immediate weakening of \(c\in Q\), then
\(D((Q\setminus\{c\})\cup\{c'\},<)\) is acyclic.
\end{enumerate}
Moreover, \(Q\) is contained in the pivot assignment of a complete profile
compatible with \(<\).
\end{lemma}

\begin{proof}
Let \(Q_0\subseteq F\) be supplied by
Lemma~\ref{lem:extract-pivot-pattern}, and fix a complete profile
\(\widehat{\mathcal P}\) compatible with \(<\) whose pivot assignment
contains \(Q_0\). First delete comparisons from \(Q_0\), one at a time, as
long as a circuit remains. The resulting pattern satisfies property~1.

Next, whenever a comparison \(c\) can be replaced by an immediate weakening
\(c'\) while preserving a circuit, perform the replacement. Every pattern
obtained remains in the pivot assignment of \(\widehat{\mathcal P}\). Indeed,
compatibility and transitivity imply that this pivot assignment contains
every immediate weakening of each of its comparisons. Moreover, every such
weakening belongs to \(F\): shrinking the source or enlarging the target is
realized by adjoining one Robinson arc to a path witnessing \(c\in F\).

Each replacement preserves property~1. To see this, put
\(Q'=(Q\setminus\{c\})\cup\{c'\}\). Removing \(c'\) gives
\(Q\setminus\{c\}\), which is acyclic. If \(d\neq c'\) and
\(Q'\setminus\{d\}\) had a circuit, replacing \(c'\) by \(c\) would
preserve that circuit because
\[
\src(c')\subseteq\src(c)
\qquad\text{and}\qquad
\tgt(c)\subseteq\tgt(c'),
\]
contradicting property~1 for \(Q\). More explicitly, if the circuit does not
use \(c'\), it is already a circuit of \(Q\setminus\{d\}\); if it does use
\(c'\), only that step is changed, and the two displayed containments preserve
its connections to the preceding and succeeding comparisons. Thus, replacing
\(c'\) back by \(c\) cannot create a failure elsewhere in the circuit.

The process terminates. An immediate weakening decreases by one
\[
(t-i)+(n-j)
\]
for a downward comparison \(i\prec_t j\), and decreases by one
\[
(j-t)+(i-1)
\]
for an upward comparison \(j\prec_t i\). At termination, properties~1 and
2 hold.
\end{proof}

Fix such a pattern \(Q\), together with a complete profile
\(\widehat{\mathcal P}\) compatible with \(<\) whose pivot assignment
contains \(Q\), and let \(C=(c_1,\ldots,c_r)\) be a circuit of minimum
length. Repeated comparisons can be bypassed, so the comparisons of
\(C\) are distinct. Property~1 then implies that \(C\) uses every comparison
of \(Q\) exactly once. We say that \(C\) \emph{jumps} after \(c_s\) if
\[
\tgt(c_s)\subsetneq\src(c_{s+1}).
\]
The two intervals are respectively the tail and the head of the jump.

\begin{lemma}[Properties of a minimal circuit]
\label{lem:minimal-circuit-properties}
The circuit \(C\) has the following properties.
\begin{enumerate}
\item If \(U\subseteq V\), where \(U\) and \(V\) are sources or targets of
comparisons of \(C\), then either \(U=V\), or \(U=\tgt(c_s)\) and
\(V=\src(c_{s+1})\) for some \(s\). Distinct comparisons have distinct
sources and distinct targets, and
\(\tgt(c_s)=\src(c_q)\) implies \(q=s+1\).

\item Consecutive comparisons with the same orientation meet at a common
pair-vertex. A downward comparison followed by an upward comparison is
separated by a jump whose ends have the same right endpoint, called a
\emph{column jump}. An upward comparison followed by a downward comparison
is separated by a jump whose ends have the same left endpoint, called a
\emph{row jump}.

\item The circuit contains at least one row jump and at least one column
jump.
\end{enumerate}
\end{lemma}

\begin{proof}
Suppose first that
\(\tgt(c_a)\subseteq\src(c_b)\) with \(b\neq a+1\). Then
\((c_b,c_{b+1},\ldots,c_a)\) is a circuit omitting at least one comparison,
contrary to the deletion-minimality of \(Q\). Now let
\(U\subseteq V\). The circuit relations show that \(U\) contains the target
of the comparison preceding it, while \(V\) is contained in the source of
the comparison following it. The preceding observation forces these two
comparisons to be consecutive. Hence either \(U=V\), or \(U\) and \(V\)
are the tail and head of one jump. The remaining assertions in part~1 follow
by applying this conclusion to equal intervals.

For part~2, write \(T=\tgt(c_s)\) and
\(R=\src(c_{s+1})\). If \(c_s=i\prec_t j\) is downward, then replacing it
by \(i\prec_t j+1\), whenever \([t,j+1]\subseteq R\), preserves the
circuit, contrary to property~2. Consequently, \(T\) and \(R\) have the
same right endpoint. The boundary case \(j=n\) gives the same conclusion
immediately. The other three source/target cases follow symmetrically.
Therefore, if the two comparisons have the same orientation, \(T=R\); if
their orientations differ, the two intervals share the endpoint asserted in
the statement.

It remains to exclude equality when the orientations differ. Suppose that a
downward comparison \(i\prec_t j\) is followed at the same vertex by an
upward comparison \(j\prec_t h\), where \(h<t\). Both belong to the pivot
assignment of \(\widehat{\mathcal P}\). We have \(h\neq i\). If \(i<h\),
compatibility gives \(h\prec_t i\), and transitivity gives
\(h\prec_t j\), contradicting \(j\prec_t h\). If \(h<i\), then
\([i,t]\subsetneq[h,t]\), contrary to part~1. Thus, the containment is
strict and gives a column jump. The row-jump case is symmetric.

Finally, the comparisons cannot all be downward: consecutive downward
comparisons visit intervals
\([p_0,p_1],[p_1,p_2],\ldots\) with strictly increasing endpoints and
cannot close. They cannot all be upward either. Hence both changes of
orientation occur, giving a row jump and a column jump.
\end{proof}

The \emph{vertices} of \(C\) are the sources and targets of its comparisons.
At a vertex \([u,v]\), a comparison made by \(u\) or \(v\) is said to meet
the vertex through that endpoint. A row jump meets both its ends through
their common left endpoint, and a column jump through their common right
endpoint.

\begin{lemma}[Staircase order and transfer map]
\label{lem:staircase-transfer}
For pair-vertices, write
\[
[u,v]\preccurlyeq_{\mathrm{st}}[u',v']
\quad\Longleftrightarrow\quad
u\leq u'\text{ and }v\leq v'.
\]
Then the following hold.
\begin{enumerate}
\item The relation \(\preccurlyeq_{\mathrm{st}}\) totally orders the vertices
of \(C\); write them as
\[
W_1\prec_{\mathrm{st}}W_2\prec_{\mathrm{st}}\cdots
\prec_{\mathrm{st}}W_N.
\]

\item Every vertex \([u,v]\) is met exactly once through \(u\) and exactly
once through \(v\).

\item The two ends of every jump are consecutive in staircase order. The
tail of a row jump precedes its head, whereas the head of a column jump
precedes its tail.

\item Let \(\mathcal A\) be the set of vertices that are not ends of a
column jump, and let \(\mathcal B\) be the set of vertices that are not ends
of a row jump. For \(W=[x,y]\in\mathcal A\), let \(\varphi(W)\) be the
other end of the comparison meeting \(W\) through \(y\). Then \(\varphi\)
is an increasing bijection from \(\mathcal A\) onto \(\mathcal B\), and
\[
W\prec_{\mathrm{st}}\varphi(W).
\]
A downward comparison goes from \(W\) to \(\varphi(W)\), and an upward
comparison from \(\varphi(W)\) to \(W\).

\item Starting at the head \(W\) of a row jump, the circuit visits
\[
W,\varphi(W),\varphi^2(W),\ldots
\]
until it reaches the tail of a column jump. Starting at the head of a column
jump, it visits the successive inverse images under \(\varphi\) until it
reaches the tail of a row jump.
\end{enumerate}
\end{lemma}

\begin{proof}
Two intervals that are not nested are comparable under
\(\preccurlyeq_{\mathrm{st}}\). It remains to exclude two vertices that are
strictly nested and hence incomparable in staircase order. Suppose, for
example, that both \([u,v]\) and \([u',v']\) are vertices of \(C\) and
\[
u<u'<v'<v.
\]
Then \([u',v']\subsetneq[u,v]\). By
Lemma~\ref{lem:minimal-circuit-properties}(1), these two vertices must be,
respectively, the tail and the head of a jump. By
Lemma~\ref{lem:minimal-circuit-properties}(2), however, the ends of a row
jump share their left endpoint and the ends of a column jump share their
right endpoint. This contradicts \(u<u'\) and \(v'<v\). The symmetric case
\(u'<u<v<v'\) is identical. Thus no two circuit vertices are incomparable,
and \(\preccurlyeq_{\mathrm{st}}\) totally orders them, proving part~1.

By Lemma~\ref{lem:minimal-circuit-properties}, the steps entering and leaving
a vertex are one of the following: two downward comparisons, two upward
comparisons, a downward comparison and a column jump, a column jump and an
upward comparison, an upward comparison and a row jump, or a row jump and a
downward comparison. Inspection of these six cases proves part~2.

For part~3, the ends of a row jump have the form
\([b,x]\subsetneq[b,y]\), and the ends of a column jump have the form
\([x,b]\subsetneq[y,b]\). A vertex strictly between the two ends in
staircase order would give a second vertex nested inside the larger end,
contrary to Lemma~\ref{lem:minimal-circuit-properties}. The stated
orientations follow from the definition of the two types of jump.

Let \(W=[x,y]\in\mathcal A\). By part~2, the step meeting \(W\) through
\(y\) is a comparison, whose other end is \([y,z]\). That other end is not
an end of a row jump and hence belongs to \(\mathcal B\). The symmetric
argument constructs the inverse map, so \(\varphi\) is a bijection. If
\(W\prec_{\mathrm{st}}W'\) are in \(\mathcal A\), their right endpoints
are distinct; these become the left endpoints of \(\varphi(W)\) and
\(\varphi(W')\), respectively. Hence \(\varphi\) is increasing. This
proves part~4.

After a row jump comes a downward comparison. A vertex entered through its
left endpoint leaves through its right endpoint, either along the comparison
to its image under \(\varphi\), or, when it lies outside \(\mathcal A\),
along the column jump of which it is the tail. This proves the first assertion
of part~5; the second is symmetric.
\end{proof}

\begin{lemma}[One jump of each kind]
\label{lem:one-jump-each}
The circuit \(C\) has exactly one row jump and exactly one column jump.
\end{lemma}

\begin{proof}
Choose the column jump whose ends
\(W_j\prec_{\mathrm{st}}W_{j+1}\) have the smallest possible index. Its
head is \(W_j\) and its tail is \(W_{j+1}\). Every vertex preceding
\(W_j\) belongs to \(\mathcal A\), and neither \(W_j\) nor \(W_{j+1}\)
is an end of a row jump.

Put \(U_0=W_j\), \(U'_0=W_{j+1}\), and define
\[
U_{s+1}=\varphi^{-1}(U_s),
\qquad
U'_{s+1}=\varphi^{-1}(U'_s)
\]
as long as both inverse images are defined. By
Lemma~\ref{lem:staircase-transfer}, the vertices
\(U_0,U_1,\ldots\) are visited after the column jump, while
\(U'_0,U'_1,\ldots\) are visited before it in reverse order.

We claim inductively that \(U_s\) and \(U'_s\) are consecutive in staircase
order, with \(U_s\) first. This is true for \(s=0\). If it holds for
\(s\), monotonicity of \(\varphi\) makes their inverse images consecutive
in \(\mathcal A\). Both precede \(W_j\), and every vertex preceding
\(W_j\) lies in \(\mathcal A\), so they are consecutive among all circuit
vertices.

The indices strictly decrease, so the process terminates. At the last pair,
one vertex is an end of a row jump. Since the pair is consecutive, part~3
of Lemma~\ref{lem:staircase-transfer} forces these two vertices to be the
tail and head of the same row jump. The row jump, the two inverse-image
chains, and the selected column jump form a closed walk containing every
vertex encountered by \(C\). As \(C\) visits each vertex only once, this
closed walk is all of \(C\). Therefore, no other row or column jump exists.
\end{proof}

\subsection{Proof of the canonical-obstruction theorem}

We briefly summarize the structure of the converse proof. First,
Lemma~\ref{lem:extract-pivot-pattern} removes the end comparisons from a
directed cycle and extracts a cyclic pivot pattern. Then
Lemma~\ref{lem:minimal-cyclic-witness} reduces it to a deletion-minimal pattern
that is also minimal under immediate weakenings. Lemma~\ref{lem:minimal-circuit-properties}
translates these two minimality conditions into restrictions on the
containments and jumps of a shortest circuit. Lemma~\ref{lem:staircase-transfer}
orders the circuit vertices and constructs the transfer map, and
Lemma~\ref{lem:one-jump-each} shows that the circuit has exactly one row jump
and one column jump. The final argument below uses this rigid structure to
show that the support has even cardinality and that the extracted pattern is
exactly some \(P_{2k}\).

\begin{proof}[Proof of Theorem~\ref{thm:canonical-obstruction-closure}]
We already proved that a copy of \(P_{2k}\) in \(F\) produces the cycle
\eqref{eq:canonical-cycle-closure}. For the converse, suppose that
\(D(\operatorname{cl}(\mathcal P),<)\) is cyclic, and let \(Q\) and \(C\)
be as above. By Lemma~\ref{lem:one-jump-each}, \(C\) has one row jump and
one column jump. Let their common endpoints be \(\beta\) and \(\gamma\),
respectively.

Let
\[
A=\{a_1<a_2<\cdots<a_m\}
\]
be the support of \(Q\). For an agent \(p\), let \(\ell(p)\) and \(r(p)\)
be the numbers of circuit vertices having left endpoint \(p\) and right
endpoint \(p\), respectively. The transfer map \(\varphi\) bijects the
vertices of \(\mathcal A\) with right endpoint \(p\) and the vertices of
\(\mathcal B\) with left endpoint \(p\). For a statement \(E\), let
\(\mathbf{1}_{\{E\}}\) denote its indicator: it equals \(1\) when \(E\)
holds and \(0\) otherwise. The two vertices outside \(\mathcal A\) are the
ends of the column jump, and both have right endpoint \(\gamma\). Hence,
the number of vertices of \(\mathcal A\) with right endpoint \(p\) is
\[
r(p)-2\mathbf{1}_{\{p=\gamma\}}.
\]
Similarly, the two vertices outside \(\mathcal B\) are the ends of the row
jump, and both have left endpoint \(\beta\). Thus, the number of vertices
of \(\mathcal B\) with left endpoint \(p\) is
\[
\ell(p)-2\mathbf{1}_{\{p=\beta\}}.
\]
Since \(\varphi\) gives a bijection between these two sets, their
cardinalities are equal, and therefore
\[
\ell(p)-2\mathbf{1}_{\{p=\beta\}}
=
r(p)-2\mathbf{1}_{\{p=\gamma\}}.
\]

Two vertices with the same left endpoint are nested and hence must be the
two ends of the row jump. Therefore, \(\ell(p)\leq1\) for
\(p\neq\beta\), while \(\ell(\beta)=2\). Symmetrically,
\(r(p)\leq1\) for \(p\neq\gamma\), while \(r(\gamma)=2\). No vertex has
right endpoint \(a_1\), whereas full support gives a vertex with left
endpoint \(a_1\). The displayed identity forces \(\beta=a_1\).
Symmetrically, \(\gamma=a_m\). For every \(a_1<p<a_m\), the identity and
full support give
\[
\ell(p)=r(p)=1.
\]

Both endpoints are nondecreasing in staircase order. Consequently, the
circuit vertices are
\[
W_1=[a_1,a_2],
\qquad
W_i=[a_{i-1},a_{i+1}],\quad 2\leq i\leq m-1,
\qquad
W_m=[a_{m-1},a_m].
\]
The row jump goes from \(W_1\) to \(W_2\), the column jump from \(W_m\)
to \(W_{m-1}\), and
\[
\varphi(W_i)=W_{i+2}
\qquad(1\leq i\leq m-2).
\]

Starting after the row jump, Lemma~\ref{lem:staircase-transfer} shows that
the circuit visits
\[
W_2,W_4,W_6,\ldots
\]
until it reaches the tail \(W_m\) of the column jump. Hence \(m\) is even;
write \(m=2k\). The complete cyclic order is
\[
W_1,W_2,W_4,\ldots,W_{2k},
W_{2k-1},W_{2k-3},\ldots,W_3.
\]
Its comparison arcs are
\[
W_{2s}\longrightarrow W_{2s+2}
\qquad\text{and}\qquad
W_{2s+1}\longrightarrow W_{2s-1}
\qquad(1\leq s\leq k-1).
\]
Substituting the formulas for the \(W_i\) shows that these comparisons are
exactly the two chains
\(\mathcal S_{\mathrm{odd}}(A)\) and
\(\mathcal S_{\mathrm{even}}(A)\). Therefore,
\[
Q=P_{2k}(A).
\]
Since \(Q\subseteq F\), the set \(F\) contains a copy of \(P_{2k}\), as
required.
\end{proof}

We now state explicitly the complete-profile characterization announced at
the beginning of the section. For a complete profile \(\mathcal P\)
compatible with \(<\), let \(\operatorname{Piv}(\mathcal P,<)\) denote its
set of pivot comparisons.

\begin{corollary}[Acyclicity of complete compatible profiles]
\label{cor:complete-profile-pattern-characterization}
Let \(\mathcal P\) be a complete preference profile compatible with a total
order \(<\). Then \(\mathcal P\) is acyclic if and only if
\(\operatorname{Piv}(\mathcal P,<)\) contains no copy of \(P_{2k}\), for
every \(k\geq2\).
\end{corollary}

\begin{proof}
Because \(\mathcal P\) is compatible with \(<\), by Lemma \ref{lem:acyclicD}, its profile digraph is
acyclic if and only if \(D(\mathcal P,<)\) is acyclic. If the pivot
assignment contains a copy of \(P_{2k}\), the canonical cycle
\eqref{eq:canonical-cycle-closure} occurs in \(D(\mathcal P,<)\).

Conversely, suppose that \(D(\mathcal P,<)\) is cyclic. In the converse
proof of Theorem~\ref{thm:canonical-obstruction-closure}, the extracted
minimal cyclic pattern \(Q\) is contained in the pivot assignment of a
complete profile compatible with \(<\) that extends \(\mathcal P\). Since
\(\mathcal P\) is already complete, this extension is \(\mathcal P\)
itself. The proof shows that \(Q=P_{2k}(A)\) for some \(k\geq2\) and some
ordered subset \(A\). Hence
\(\operatorname{Piv}(\mathcal P,<)\) contains a copy of \(P_{2k}\).
\end{proof}

Together with Proposition~\ref{prop:canonical-pattern-minimality}, this
corollary shows that the family \(\{P_{2k}:k\geq2\}\) is irredundant: every
member is a minimal obstruction to acyclicity.

For locally coherent partial profiles, combining
Theorem~\ref{thm:canonical-obstruction-closure} with
Lemma~\ref{lem:closure-same-reachability} gives the corresponding fixed-order
compatibility formulation.

\begin{corollary}[Forbidden-pattern characterization]
\label{cor:canonical-obstruction-closure}
Let \(\mathcal P\) be a locally coherent partial preference profile, and
let \(<\) be a total order on its ground set. Then \(<\) is compatible
with \(\mathcal P\) if and only if \(F(\mathcal P,<)\) contains no copy of
\(P_{2k}\), for every \(k\geq2\).
\end{corollary}

\begin{proof}
By the fixed-order acyclicity characterization, \(<\) is compatible with
\(\mathcal P\) if and only if \(D(\mathcal P,<)\) is acyclic. By
Lemma~\ref{lem:closure-same-reachability}, this holds if and only if
\(D(\operatorname{cl}(\mathcal P),<)\) is acyclic. The conclusion now
follows from Theorem~\ref{thm:canonical-obstruction-closure}.
\end{proof}


\section{Applications to the stable roommates problem}
\label{sec:related-applications}

Recall that a matching is \emph{stable} if it has no blocking pair, that is, no pair of agents who both prefer each other to their assigned partners. By Proposition~\ref{prop:compatible-single-peaked}, under our assumptions of complete, strict, and narcissistic preferences, compatible orders coincide with single-peaked orders. Bartholdi and Trick~\cite{bartholdi1986stable} proved that every such profile on an even number of agents admits a unique perfect stable matching. It is obtained recursively by matching two mutual first choices and removing them from the profile. Bredereck et al.~\cite{bredereck2020stable} extended this procedure to preferences with ties and gave an \(O(n^2)\)-time implementation.

Thus, acyclicity is not needed for the existence or uniqueness of the stable matching. Its role is to provide a single global ranking of the unordered pairs, allowing us to derive the following consequences from the results of Abraham et al.~\cite{Abraham01012008}.

\begin{corollary}
\label{cor:globally-ranked-matching}
Let \(S\) be a finite set of an even number of agents, and let
\(\mathcal P\) be a strict acyclic preference profile on \(S\) admitting
a compatible order. Its unique perfect stable matching \(M\) is popular
and is the unique rank-maximal, egalitarian, and minimum-regret weakly
stable matching. In particular, \(M\) is a maximum-cardinality weakly
stable matching and has no weakly blocking pair.
\end{corollary}

\begin{proof}
By Proposition~\ref{prop:compatible-single-peaked} and the result of
Bartholdi and Trick~\cite{bartholdi1986stable}, the existence and uniqueness
of the perfect stable matching \(M\) follow solely from the fact that
\(\mathcal P\) admits a compatible order, acyclicity is not needed for this
conclusion. Acyclicity is used only to obtain a strict dissimilarity realizing
\(\mathcal P\), whose values provide the global ranking of unordered pairs
required to apply the results of Abraham et al.~\cite{Abraham01012008}.
Since the preferences are strict, weak and strong stability coincide.

Abraham et al.~\cite{Abraham01012008} prove that every rank-maximal matching in a globally ranked-pairs instance is weakly stable. Hence, uniqueness of the stable matching implies that \(M\) is the unique rank-maximal matching. It is also the unique egalitarian and minimum-regret weakly stable matching. Since \(M\) is perfect and stable, it has maximum cardinality and no weakly blocking pair.

Finally, \(M\) is popular. Indeed, for every pair
\(\{x,y\}\in N\setminus M\) of any other matching \(N\), stability of
\(M\) implies that at least one of \(x\) and \(y\) prefers its partner
in \(M\) to its partner in \(N\). Therefore, \(N\) cannot receive more
votes than \(M\).
\end{proof}

\section{Discussion and future work}
\label{sec:discussion}

This work gives an ordinal formulation of strict Robinson spaces. Rather than taking the numerical dissimilarity values as primitive, we retain only the preference profile that they induce and ask whether those comparisons admit a compatible linear order. This change of viewpoint leads to a directed constraint digraph and to algorithmic characterizations of Robinson compatibility for complete and partial preference profiles. To the best of our knowledge, this is the first treatment of Robinson spaces in which preference profiles, rather than the exact dissimilarity values, are the primary objects.

The closure-based characterization complements these algorithmic results
with an explicit obstruction theory. For a fixed order and a locally
coherent partial profile, cyclicity of the closed constraint digraph is
equivalent to the presence of a copy of \(P_{2k}\) among its pivot
comparisons. The closure is essential here since an obstruction need not contain
one of these patterns among its initially specified comparisons, but a
canonical pattern appears literally once all implied comparisons are made
explicit. This isolates the global obstruction from the local consistency
conditions imposed on each preference order.
The ordinal formulation is useful in settings where only rankings are observed or meaningful. The matching application developed above is one example.

The same approach suggests extensions beyond linear Robinson spaces. For circular Robinson spaces, one could replace linear betweenness by cyclic betweenness and add the corresponding circular Robinson arcs to the profile digraph. For Tree-Robinson spaces, the candidate object would be a tree, and the additional arcs would encode monotonicity along each tree path. In both cases, a natural objective is to determine whether compatibility is again equivalent to acyclicity of an appropriate constraint digraph and whether an analogue of the canonical family \(P_{2k}\) describes the closed obstructions. These questions would clarify how much of Robinson structure is genuinely metric and how much is already determined by ordinal preference information.

\vspace{0.5cm}
\textbf{Declaration of generative AI and AI-assisted technologies in the writing process:} 
During the preparation of this work, the authors used OpenAI Codex,
an AI assistant based on GPT-5, and Anthropic's Claude Sonnet 
to assist in drafting and proofreading this document. The authors subsequently reviewed and edited all generated
content and take full responsibility for the content of the article.

\bibliographystyle{elsarticle-num}
\bibliography{references}

\end{document}